\documentclass[a4paper, 11pt]{article}
\pdfoutput=1
\usepackage{jheppub}
\usepackage[utf8]{inputenc}

\usepackage{xcolor}

\definecolor{lcolor}{rgb}{0.5,0,0}
\definecolor{citcolor}{rgb}{0,0.3,0.0}

\usepackage{amsmath}
\usepackage{amssymb}
\usepackage{tikz}
\usepackage{siunitx}
\usepackage{physics}
\usepackage{slashed}

\usepackage{overpic}

\usepackage{graphicx}

\usepackage{mathtools}

\usepackage{subcaption}

\newcommand{\xt}{{\mathbf{x}}}

\newcommand{\kt}{{\mathbf{k}}}

\newcommand{\Hsoft}{\mathcal{H}_\text{soft}}

\newcommand{\nc}{N_c}

\newcommand{\zmin}{z_\text{min}}

\newcommand{\cl}{\text{cl}}

\newcommand{\xbj}{{x_\text{Bj}}}

\newcommand{\su}{\text{SU}}

\newcommand{\as}{\alpha_s}

\author[a,b,c]{Zhong-Bo Kang}
\author[d]{and Jani Penttala}

\affiliation[a]{Department of Physics and Astronomy, University of California, Los Angeles, CA 90095, USA}
\affiliation[b]{Mani L. Bhaumik Institute for Theoretical Physics, University of California, Los Angeles, CA 90095, USA}
\affiliation[c]{Center for Frontiers in Nuclear Science, Stony Brook University, Stony Brook, NY 11794, USA}

\affiliation[d]{Universit\'e Paris-Saclay, CNRS/IN2P3, IJCLab,
F-91405 Orsay, France}

\emailAdd{zkang@physics.ucla.edu}
\emailAdd{jani.penttala@ijclab.in2p3.fr}

\abstract{
We present a formalism for calculating next-to-leading order (NLO) cross sections at small $x$ using a target rapidity regulator. In this formalism, we divide the hard impact factor into modes collinear with the projectile and soft modes, based on their rapidity. The collinear modes agree with the previous NLO calculations using a projectile rapidity regulator, and the role of the soft modes amounts to shifting the small-$x$ Wilson-line correlators to target rapidity. We show how the soft modes can be defined as a differential operator acting on the Wilson lines, and we derive the NLO JIMWLK evolution with a target rapidity regulator. Combined with the existing NLO calculations at small $x$ using a projectile rapidity regulator, this procedure allows for an efficient method for calculating NLO cross sections in terms of the target rapidity regulator.
}

\begin{document}
\title{Shifting small-$x$ Wilson lines to target rapidity}

\maketitle

\section{Introduction}
\label{sec:introduction}

In the high-energy limit of scattering, the interaction with a nucleon or nuclear target can be described as an instantaneous shockwave, which leads to high-energy factorization.
In this formalism, partons with a large projectile momentum component form the perturbative impact factor, whereas partons with a large target momentum component are defined as part of the target shockwave.
The interaction of partons with the target shockwave is given by nonperturbative Wilson-line correlators that carry the information about the inner structure of the target.
This division of partons in terms of their momentum leads to a factorization in terms of rapidity.
Starting at next-to-leading order (NLO), the rapidity factorization will naturally lead to rapidity divergences that need to be regularized.
Through renormalization, the rapidity divergences are absorbed into the high-energy evolution of the Wilson-line correlators, given by the JIMWLK evolution~\cite{Jalilian-Marian:1997qno,Jalilian-Marian:1997ubg,Kovner:2000pt,Iancu:2000hn,Mueller:2001uk}.
This renders the remaining observables finite and enables phenomenological studies in this high-energy regime of QCD.

While the high-energy factorization has not so far been rigorously proven, it has been applied in high-energy collisions with great success.
In recent years, the perturbative accuracy of calculations has been pushed to NLO
(see e.g. Refs.~\cite{Gelis:2010nm,Kovchegov:2012mbw,Morreale:2021pnn} for reviews), including
the NLO evolution equations~\cite{Balitsky:2007feb,Balitsky:2013fea,Kovner:2013ona,Kovner:2014lca}
and NLO impact factors for DIS~\cite{Balitsky:2010ze,Beuf:2017bpd,Hanninen:2017ddy,Ducloue:2017ftk,Beuf:2020dxl,Beuf:2021qqa,Beuf:2021srj,Beuf:2022ndu},
diffractive DIS~\cite{Beuf:2022kyp,Beuf:2024msh},
forward hadron and jet production~\cite{Chirilli:2011km,Chirilli:2012jd,Ducloue:2016shw,Iancu:2016vyg,Liu:2019iml,Liu:2022ijp},
dijets~\cite{Caucal:2022ulg,Taels:2022tza,Caucal:2024nsb}, and exclusive vector mesons~\cite{Mantysaari:2021ryb,Mantysaari:2022bsp,Mantysaari:2022kdm}, 
where it has been shown that the Wilson-line correlators can be consistently renormalized to absorb the rapidity divergences. Although the resulting cross sections are finite, they have been found to contain large logarithms that can drive them negative in some kinematic regions~\cite{Stasto:2014sea,Lappi:2015fma,Ducloue:2017ftk}.
These problems at NLO arise because of the rapidity regularization scheme that is based on projectile rapidity, instead of the target rapidity that is more natural for the renormalization of the Wilson-line correlators.
To resolve these issues and properly factorize the Wilson-line correlators in terms of the target rapidity, several solutions have been proposed in the literature.
These include resummations of the transverse logarithms~\cite{Iancu:2015joa,Iancu:2015vea,Lappi:2016fmu,Ducloue:2019jmy}, inclusion of a kinematic constraint that enforces an ordering of gluon emissions based on their lifetime~\cite{Stasto:2014sea,Beuf:2014uia,Watanabe:2015tja,Ducloue:2019ezk,Taels:2022tza,Caucal:2022ulg,Caucal:2024nsb,Caucal:2024bae,Caucal:2025mth}, and alternative regulator schemes formulated directly in terms of target rapidity~\cite{Liu:2019iml,Kang:2019ysm,Liu:2020mpy,Liu:2022ijp,Altinoluk:2025tms,Altinoluk:2026oit,Kang:2014lha}.

In this work, we want to expand on the formulation of high-energy factorization and the role of different modes based on their rapidity, leading to a natural adoption of the $\eta$-regulator scheme~\cite{Chiu:2011qc,Chiu:2012ir} that is widely used in soft--collinear effective theory (SCET)~\cite{Bauer:2000yr,Bauer:2002nz}.
As we will explain, this rapidity regulator will lead to a renormalization in terms of the target rapidity, with the advantage of being able to use the previous results in the projectile rapidity by only including the contribution from the soft modes.

The article is structured as follows.
In Sec.~\ref{sec:theory}, we discuss high-energy factorization, separation into different modes in terms of rapidity, and our regularization scheme. 
This results in an additional soft function that is calculated in Sec.~\ref{sec:soft_contribution}, which will shift the Wilson lines from the projectile to target rapidity as explained in Sec.~\ref{sec:renormalization}.
We will explicitly show how this shift affects the 2- and 4-point Wilson-line correlators in Sec.~\ref{sec:Wilson-line-shift}, and use it to derive the NLO JIMWLK in target rapidity in Sec.~\ref{sec:JIMWLK}.
Finally, we summarize our results in Sec.~\ref{sec:conclusions}.

\section{Shockwave limit and the high-energy factorization}
\label{sec:theory}

A convenient framework for calculations in the high-energy limit is the shockwave approximation, where particles interact with the target nucleon or nucleus eikonally~\cite{Balitsky:1995ub}.
This approach can be justified by considering the lifetime of partons from the projectile relative to the duration of the scattering off the target.
This gives us an expansion parameter
\begin{equation}
\label{eq:x}
    x \equiv \frac{\Delta P^-}{P^-} \ll 1,
\end{equation}
where $P^-$ is the minus momentum of the target and $\Delta P^-$ corresponds to the momentum exchanged with the target.
We are working in a frame where the projectile and the target have no transverse momentum, the target carries a large minus momentum $P^-$, and the projectile carries a large plus momentum.
The plus and minus momenta are defined with the vectors $n = \frac{1}{\sqrt{2}}(1,0,0,-1)$ and $\bar n = \frac{1}{\sqrt{2}}(1,0,0,1)$ such that $p^+ = p \vdot n = \frac{1}{\sqrt{2}} ( p^0 + p^z )$ and  $p^- = p \vdot \bar n = \frac{1}{\sqrt{2}} ( p^0 - p^z )$.
The smallness of the momentum fraction $x$ in Eq.~\eqref{eq:x} suggests that the partons exchanged with the target have a small minus momentum,
and an expansion around $x$ then corresponds to an expansion in terms of the eikonality of the scattering.
In this work, our focus is on the leading term in the expansion, corresponding to the full eikonal approximation.

The expansion around the eikonality of the scattering leads to the high-energy factorization.
Schematically, this allows us to write the observable of interest, such as a cross section, in terms of a perturbative impact factor ${H}$ and a nonperturbative matrix element $\mathcal{W}$:
\begin{equation}
    \sigma = {H} \otimes \mathcal{W}.
\end{equation}
In the eikonal limit, the matrix element $\mathcal{W}$ consists of Wilson-line correlators, corresponding to particles propagating through the color field of the target nucleon or nucleus.
The hard impact factor ${H}$, on the other hand, can be calculated through standard covariant perturbation theory or expressed through light-cone wave functions calculated using light-cone perturbation theory.
The factorization can be physically understood by introducing a factorization scale $x_F$ such that all of the particles with a small momentum fraction ($x < x_F$) are included in the hard impact factor, and particles with a large minus momentum  ($x > x_F$) are absorbed into the matrix element describing the target. 
These statements can be made more precise by considering the high-energy factorization as an operator-product expansion in terms of the expansion parameter $x$:
\begin{equation}
    \sigma = \sum_i x^i \mathcal{C}_i(x/x_F) \mathcal{O}_i(x_F),
\end{equation}
where the cutoff $x_F$ acts as a factorization scale and the subleading terms in $x^i$ correspond to corrections in eikonality.
Here we note that the Wilson coefficients $\mathcal{C}_i$ generically depend on the ratio $x/x_F$ in the form of logarithms $\as^k \log^k( x/x_F )$.
This suggests a choice of $x_F \sim x$ to improve the perturbative expansion, allowing us to absorb most of the $x$-dependence into the nonperturbative matrix elements $\mathcal{O}_i$.
At the eikonal level, the nonperturbative part is simply given by Wilson-line correlators corresponding to the Fock state interacting with the shockwave.
We can thus write the eikonal result as
\begin{equation}
\label{eq:factorization_minus}
    \sigma \overset{x \to 0}{=} \sum_k  H^{\bar n}_k(x/x_F) \otimes \mathcal{W}_k(x_F),
\end{equation}
where the sum goes over the different Fock states.
The product of the impact factor $H^{\bar n}_k$ with the Wilson-line correlator $\mathcal{W}_k$ is generally integrated over the transverse coordinates and the plus momenta of the particles in the Fock state.
The notation $H^{\bar n}$ refers to the separation in terms of the $\bar n$-collinear modes, i.e. the minus momentum.

In practice, working with a cutoff is not very convenient for perturbative calculations, and instead other methods for separating the small-$x$ and large-$x$ modes are introduced.
Generally, these act as regulators of otherwise divergent integrals, as without the cutoff $x_F$ (i.e. setting $x_F \mapsto 0$) the logarithmic terms $\log^k(x/x_F)$ would lead to divergences in the impact factor.
These divergences belong to the class of rapidity divergences that cannot be regulated with dimensional regularization alone.
Different choices for the rapidity regulator, however, can affect the physical division between the different modes.
To illustrate this, let us consider the regulators of Refs.~\cite{Altinoluk:2025tms,Altinoluk:2026oit} where the rapidity divergences are regulated by introducing additional powers of longitudinal momenta (see also Refs.~\cite{Chiu:2011qc,Chiu:2012ir,Becher:2011dz} for similar regulators in SCET).
As either plus or minus momenta can be used to regulate the rapidity divergences, we have different choices for the regulator:
\begin{enumerate}
\item \textit{Projectile rapidity regulator}\footnote{Note that we use a different sign for $\eta$ from Refs.~\cite{Altinoluk:2025tms,Altinoluk:2026oit} to simplify the relation to the target rapidity regulator.}:
    The integral over the gluon's plus momentum $k^+$ is replaced with
\begin{equation}
\label{eq:projectile_reg}
    \int_0^\infty\frac{\dd{k^+}}{k^+}\, (\cdots) \mapsto 
    \int_{0}^\infty \frac{\dd{k^+}}{k^+}\, 
    \qty(
    \frac{\nu^+}{k^+}
    )^\eta\, (\cdots).
\end{equation}
\item \textit{Target rapidity regulator}: 
    The integral over the gluon's plus momentum $k^+$ is replaced with
\begin{equation}
\label{eq:target_reg}
    \int_0^\infty \frac{\dd{k^+}}{k^+}\, (\cdots) \mapsto 
    \int_{0}^\infty \frac{\dd{k^+}}{k^+}\, 
    \qty(
    \frac{\nu^-}{k^-}
    )^\eta\,
    (\cdots)
    =
    \int_{0}^\infty \frac{\dd{k^+}}{k^+}\, 
    \qty(
    \frac{2k^+\nu^-}{\kt^2}
    )^\eta\,
    (\cdots),
\end{equation}
where $\kt$ is the transverse momentum of the gluon.
\end{enumerate}
Additionally, integrals over the transverse momenta are regularized using the standard dimensional regularization with $D=4-2\varepsilon$.
We must then first expand around $\eta \mapsto 0$ before setting $\varepsilon \mapsto 0$ for the transverse momenta,
which ensures that we are using the rapidity regulator to regulate \textit{only} the rapidity divergences that cannot be regulated with dimensional regularization alone.
Furthermore, these rapidity regulators introduce an additional momentum scale $\nu$ that plays a similar role as the momentum scale $\mu$ in dimensional regularization.
We note that to preserve Lorentz invariance under longitudinal boosts the momentum scale $\nu$ has to transform as a plus momentum for the projectile rapidity regulator and minus momentum for the target rapidity regulator, which we make explicit by denoting $\nu^\pm$.
Through renormalization of the Wilson-line correlators (the matrix element $\mathcal{W}$),
the scale $\nu$ will eventually be connected to a suitable momentum scale of the target.
These rapidity regulators act analogously to a hard cutoff for the plus or minus momenta of the gluons,
with the scale $\nu$ playing the role of the cutoff.
    
While the target rapidity regulator would be more natural for the shockwave limit as it directly separates different modes based on the target momentum component (i.e. the minus momentum) and hence leads to an expansion around the $x$-variable, the most common scheme for NLO calculations is in terms of the projectile rapidity.
This is mostly due to its convenience in calculating the impact factor that generally does not have a natural minus momentum scale but does have a plus momentum scale given by the momentum of the projectile.
Additionally, calculations with the target rapidity regulator are generally more complicated due to the additional powers of the transverse momentum in Eq.~\eqref{eq:target_reg}, leading to Fourier transforms that are difficult to evaluate~\cite{Altinoluk:2025tms,Altinoluk:2026oit}.

To resolve these issues, one can further factorize the impact factor ${H}^{\bar n}$ into 
$n$-collinear and soft modes according to the power counting of SCET. 
This leads to the following schematic factorization
\begin{equation}
    \sigma = {H}^{n} \otimes S \otimes \mathcal{W}
\end{equation}
where $S$ is the soft function mixing $n$- and $\bar n$-collinear modes and ${H}^n$ is now calculated using a projectile rapidity regulator.
A convenient way to calculate the impact factor and soft function is by using the $\eta$ regulator that has been widely used in SCET and TMD factorization to calculate pieces corresponding to different modes separately~\cite{Chiu:2011qc,Chiu:2012ir}.
The connection of this factorization scheme to the target rapidity regulator can be understood through the method of regions~\cite{Beneke:1997zp} as follows.
Parametrizing the on-shell gluon momentum by its rapidity,
$k^\pm = \frac{\abs{\kt}}{\sqrt2} e^{\pm y}$, we have
$\sqrt{2} k^z = k^+ - k^- = \sqrt{2}\abs{\kt}\sinh y$.
In the limit $y\to-\infty$, where the rapidity divergence of the impact factor
originates, $\sqrt2\abs{k^z} \to k^-$, whereas for large positive $y$ the full
integrand is cut off by the projectile kinematics ($k^+ < q^+$, with $q^+$ the plus momentum of the projectile).
Consequently, the target rapidity regulator~\eqref{eq:target_reg} can be replaced by
the symmetric $\eta$-regulator of Refs.~\cite{Chiu:2011qc,Chiu:2012ir},
\begin{equation}
\label{eq:symmetric_reg}
    \qty(\frac{\nu^-}{k^-})^\eta \;\mapsto\; \qty(\frac{\nu^-}{\sqrt2\abs{k^z}})^\eta ,
\end{equation}
as the two differ by the factor $\abs{1-e^{2y}}^{-\eta}$, which tends to unity as
$y\to-\infty$ and therefore only changes the result at $\order{\eta}$.

We then evaluate the integrals with the regulator~\eqref{eq:symmetric_reg} using the
method of regions, distinguishing gluons by the scaling of their plus momentum
relative to the projectile scale $q^+$:
\begin{enumerate}
    \item \textit{$n$-collinear modes} ($k^+ \sim q^+$):
    In this region $k^+ \gg k^-$, so that $\sqrt2\abs{k^z} \approx k^+$ and
    \begin{equation}
    \int_0^\infty \frac{\dd{k^+}}{k^+} \qty(\frac{\nu^-}{\sqrt2\abs{k^z}})^\eta (\cdots)
    \mapsto
    \int_0^\infty \frac{\dd{k^+}}{k^+} \qty(\frac{\nu^-}{k^+})^\eta (\cdots),
    \end{equation}
    with the full integrand kept. This is the same as the projectile rapidity
    regulator~\eqref{eq:projectile_reg}, although $\nu$ still
    transforms as a minus momentum; boost invariance is restored only in the sum of
    the $n$-collinear and soft contributions.
    \item \textit{Soft modes} ($k^+ \ll q^+$):
    Here the integrand is expanded around $k^+ \to 0$, which amounts to the eikonal
    approximation for the gluon, while the regulator~\eqref{eq:symmetric_reg} is kept
    unexpanded since no hierarchy between $k^+$ and $k^-$ exists in this region.
    The eikonal integrand is boost invariant, $\int \dd{k^+}/k^+ = \int \dd{y}$, and the
    regulator acts as $e^{-\abs{y}\eta}$ at large $\abs{y}$, regulating both
    $y\to+\infty$ and $y\to-\infty$.
\end{enumerate}
The overlap of the two regions is scaleless and vanishes~\cite{Manohar:2006nz}. 
Note that the $n$-collinear integrals converge only for $\eta<0$, whereas the soft integrals converge for $\eta>0$; as usual in the method of regions, each region is defined by analytic continuation in $\eta$.
The divergence of the soft
modes at $y\to+\infty$ cancels the $k^+\to0$ divergence of the $n$-collinear modes,
while the divergence at $y\to-\infty$ is the target-side rapidity divergence that is
absorbed into the Wilson-line correlators. In this way, the sum of the $n$-collinear
impact factor and the soft function reproduces the result obtained with the target
rapidity regulator. This separation has to be performed for every gluon in the
calculation.

In terms of the bare quantities, the full factorization formula can be written as
\begin{equation}
\label{eq:factorization_SCET_bare}
    \sigma = \sum_{k l} H^{n}_k(\nu^-) S_{kl}(\nu^-) \mathcal{W}^{(0)}_l(\nu^-),
\end{equation}
where in general the soft modes form a matrix $S_{kl}$ that can mix different Fock states.
The renormalization of the Wilson lines is generically done using
\begin{equation}
    \mathcal{W}(x_F) = \mathcal{W}^{(0)}(\nu^-) - \frac{1}{\eta} \qty( \frac{\nu^-}{ x_F P^-} )^\eta \mathcal{H}^\eta \mathcal{W}(x_F)
\end{equation}
which leads to the introduction of the factorization scale $\nu^-_F = x_F P^-$, where it is natural to extract the momentum scale $P^-$ of the target to make the Lorentz invariance of the cross section manifest and instead work with the factorization scale $x_F$ analogous to the expansion parameter $x$.
The operator $\mathcal{H}^\eta$ generates the JIMWLK evolution of the Wilson-line correlators and will be discussed further later.
After renormalizing the Wilson-line correlators, all of the dependence on $\nu^-$ cancels and we are led to the factorization of the form in
Eq.~\eqref{eq:factorization_minus}.
A related factorized form for inclusive DIS at small $x$ was derived using Glauber operators in SCET~\cite{Neill:2023jcd}.

As the $n$-collinear impact factor agrees with the result obtained with the projectile rapidity regulator, up to $\nu^+ \to \nu^-$, the difference between the projectile and target rapidity regulators can then be directly attributed to the soft modes.
The soft modes can only affect quantities that are rapidity-divergent, and hence the effect of the soft contribution depends on the quantities that require rapidity regularization.
Additionally, because of the eikonal approximation applied when calculating soft modes, these contributions are insensitive to the details of the hard scattering and only know about the general color flow.
This means that, in general, the soft contribution in the process is completely determined by the operators requiring rapidity regularization,
which in the shockwave approximation corresponds to the Wilson-line correlators.
It turns out that
the calculation of the soft modes for a general Wilson-line correlator can  be done in a universal way that is completely analogous to the calculation of their high-energy evolution, given by the JIMWLK equation, which makes converting from projectile to target rapidity regulator straightforward.
In the next Section, we will derive the soft gluon contribution at one-loop level that is required for performing this change of the rapidity regulator at the NLO accuracy.

\section{Calculating the soft gluon contribution}
\label{sec:soft_contribution}

Due to the method of regions, the soft gluons generically factorize from the hard part of the scattering.
This follows from using the eikonal approximation with $k^+ \approx 0$ for the soft gluons compared to the rest of the plus momenta, meaning that the soft gluons are blind to the overall kinematics of the hard process.
Instead, we can replace the hard particles with gauge links corresponding to their representation, meaning that the soft gluons only know about the color flow of the process.
This simplifies the calculations tremendously and makes it possible to calculate the soft gluon contribution in a generic way that can be applied for any process of interest.
In fact, the diagrams for the soft gluon contribution are exactly the same as those required for calculating the JIMWLK evolution~\cite{Jalilian-Marian:1997qno,Jalilian-Marian:1997ubg,Mueller:2001uk,Iancu:2000hn,Kovner:2000pt} of the corresponding Wilson-line correlator, as we will shortly see.
We can then use much of the machinery developed for calculating and simplifying the JIMWLK evolution.

\subsection{Calculating the diagrams}

\begin{figure}
    \centering
    \begin{equation*}
           \begin{array}{l}
        \begin{overpic}[width=0.3\linewidth]{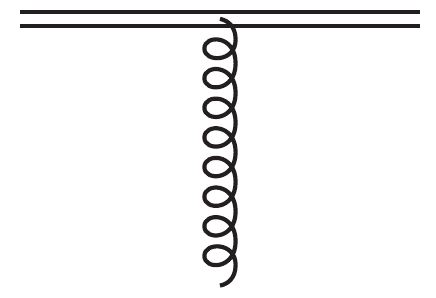}
            \put(65,35){$q$}
            \put(60,10){$a,\mu$}
            \put(50,72){$x$}
            \put(5,72){$x_i$}
            \put(90,72){$x_f$}
            \put(5,50){$A$}
            \put(90,50){$B$}
        \put(60,45){\vector(0,-1){20}}
        \end{overpic}
\end{array}
= - i g_s g^{\mu -}  T_{BA}^a
\int_{x_i^+}^{x_f^+} \dd{x^+}
 e^{i q \vdot x}
    \end{equation*}
    \caption{Feynman rule for a gluon interacting with a gauge link in a general representation.
        Here $x_i$ and $x_f$ denote the initial and final light-cone times that the gauge link connects to,
        and the color matrix $T^a_{BA}$ is in the $\su(\nc)$ representation of the gauge link.
    }
    \label{fig:eikonal_rule}
\end{figure}

\begin{figure}
    \centering
\begin{align*}
     \begin{array}{l}
\begin{overpic}[width=0.3\textwidth]{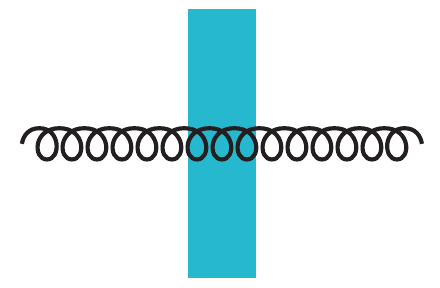}
    \put(48,40){$\xt_i$}
    \put(25,45){$k$}
    \put(75,45){$k'$}
    \put(-2,42){$a, \mu$}
    \put(90,42){$c, \nu$}
        \put(15,40){\vector(1,0){20}}
        \put(65,40){\vector(1,0){20}}
\end{overpic}
\end{array}
=&
-2 k^+ g^{\mu \nu}   2\pi\delta( k^{\prime +} - k^+)
   \int\dd[D-2]{\xt_i} 
     e^{-i \xt_i \vdot (\kt' -\kt)} 
     U^{ca}_i 
\end{align*}
    \caption{Feynman rule for a gluon crossing the shockwave.
    Here $U$ is a Wilson line in the adjoint representation that depends on the transverse coordinate $\xt_i$, defined as $U_i \equiv V_i$ in Eq.~\eqref{eq:Wilson_line} with $R_i = A$.
    }
    \label{fig:shockwave_rules}
\end{figure}

For the calculation, we only need the Feynman rules shown in Figs.~\ref{fig:eikonal_rule} and \ref{fig:shockwave_rules} that correspond to a gluon attaching to a Wilson line and a gluon crossing the shockwave, respectively~\cite{Bhattacharya:2025fnz}.
For simplicity, we will only consider a process with two generic gauge links
defined as
\begin{equation}
    \mathcal{W}_i \equiv \mathcal{P} \exp( - i g_s \int_{-\infty}^\infty \dd{x^+} A^{a-}(\xt_i, x^+) T^a_{R_i} )
\end{equation}
at fixed transverse coordinates $\xt_i$.
Here the path-ordering $\mathcal{P}$ goes from right to left, such that the color index at the initial time ($x^+ = -\infty$) is on the right.
We have also not specified the representation $R_i$ of the Wilson line but instead keep it general.
The most common representations ($F = $ fundamental, $\overline F = $ antifundamental, $A$ = adjoint) are given by:
\begin{align}
    [T^a_F]_{ij} &= t_{ij}^a,
    &
    [T^a_{\overline F}]_{ij} &= - (t^a_{ij})^* = -t^a_{ji},
    &
    [T^a_A]_{ij} = -i f^{aij},
\end{align}
where $t^a_{ij}$ are the standard generators  and $f^{abc}$ the corresponding structure constants of the SU($\nc$) algebra
\begin{equation}
    [t^a, t^b] = i f^{abc} t^c.
\end{equation}

With this notation, the LO contribution from two gauge links crossing the shockwave is simply given by
\begin{equation}
    \label{eq:LO}
    V_1 \otimes V_2,
\end{equation}
where $\otimes$ indicates a tensor product in color space and we leave the color indices implicit.
The Wilson lines $V_i$ now only contain contributions from the classical gluon field $A_\cl$ of the target:
\begin{equation}
\label{eq:Wilson_line}
    V_i \equiv \mathcal{P} \exp( - i g_s \int_{-\infty}^\infty \dd{x^+} A_\cl^{a-}(\xt_i, x^+) T^a_{R_i} ).
\end{equation}
Perturbative gluons have to be computed separately, and these will give rise to the soft gluon contribution at higher orders.

\begin{figure}
	\centering
    \begin{subfigure}{0.23\textwidth}
        \centering
        \begin{overpic}[width=\linewidth]{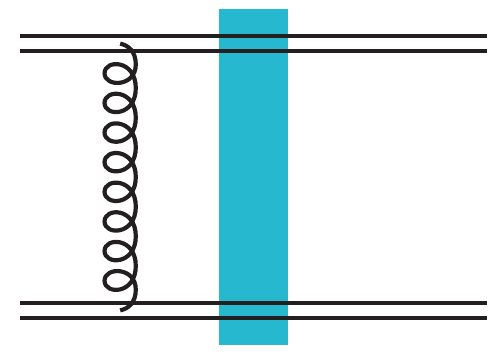}
            \put(8,35){$k$}
            \put(46,52){$\xt_1$}
            \put(46,16){$\xt_2$}
        \put(17,45){\vector(0,-1){20}}
        \end{overpic}
        \caption{}
        \label{fig:soft_gluon_a}
    \end{subfigure}
    \begin{subfigure}{0.23\textwidth}
        \centering
        \begin{overpic}[width=\linewidth]{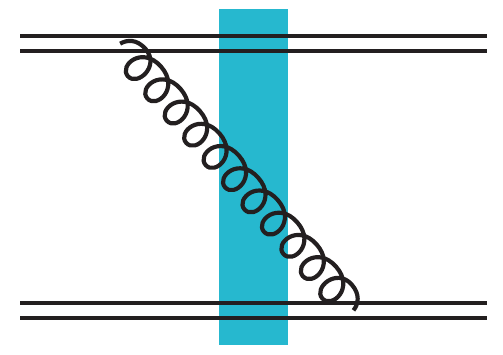}
            \put(23,35){$k$}
            \put(72,28){$k'$}
            \put(46,52){$\xt_1$}
            \put(46,16){$\xt_2$}
        \put(26,48){\vector(1,-1){14}}
        \put(64,30){\vector(1,-1){14}}
        \end{overpic}
        \caption{}
        \label{fig:soft_gluon_b}
    \end{subfigure}
    \begin{subfigure}{0.23\textwidth}
        \centering
        \begin{overpic}[width=\linewidth]{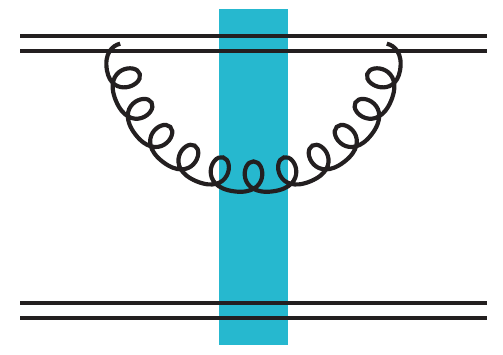}
            \put(15,30){$k$}
            \put(78,30){$k'$}
            \put(46,52){$\xt_1$}
            \put(46,16){$\xt_2$}
        \put(20,45){\vector(1,-1){14}}
        \put(68,30){\vector(1,1){14}}
        \end{overpic}
        \caption{}
        \label{fig:soft_gluon_c}
    \end{subfigure}
    \begin{subfigure}{0.23\textwidth}
        \centering
        \begin{overpic}[width=\linewidth]{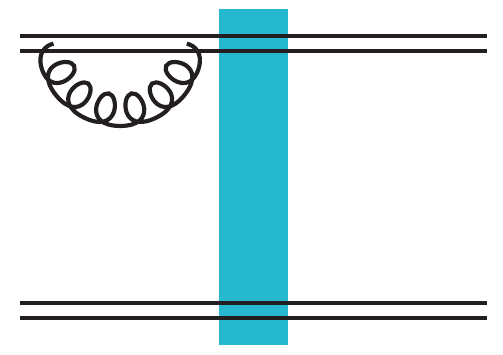}
            \put(20,30){$k$}
            \put(46,52){$\xt_1$}
            \put(46,16){$\xt_2$}
        \put(15,40){\vector(1,0){20}}
        \end{overpic}
        \caption{}
        \label{fig:soft_gluon_d}
    \end{subfigure}
    \caption{Feynman diagrams for calculating the soft gluon contribution.
    }
    \label{fig:soft_gluons}
\end{figure}

At NLO, we need to consider corrections from perturbative gluons.
In the eikonal approximation, the shockwave is localized such that the background field $A_\cl$ is non-zero only around the light-cone time $x^+ \approx 0$.
Conversely, we can ignore the perturbative gluon contributions inside the shockwave, and instead consider contributions at times $x^+ \neq 0$.
For the case of the two gauge links at the NLO accuracy, this leads to the diagrams shown in Fig.~\ref{fig:soft_gluons}, along with their symmetric counterparts.

Using the Feynman rule from Fig.~\ref{fig:eikonal_rule},
Diagram~\ref{fig:soft_gluon_a} gives us the following contribution:
\begin{equation}
\begin{split}
   F^{\ref{fig:soft_gluon_a}} = &
   (-ig_s \mu^\varepsilon)^2  
    [V_1 T_{R_1}^a] \otimes [V_2 T_{R_2}^a]
   \int \frac{\dd[D]{k}}{(2\pi)^D}
    \frac{i\Pi^{--}(k)}{ k^2 + i\varepsilon  }
    \int_{-\infty}^0 \dd{x_1^+} \dd{x_2^+} e^{i k^- (x_1^+ - x_2^+)}
    e^{-i \kt \vdot \xt_{12}} \\
    =&
    - i g_s^2  \mu^{2\varepsilon}
     [V_1 T_{R_1}^a] \otimes [V_2 T_{R_2}^a]
    \int \frac{\dd[D]{k}}{(2\pi)^D}
    \frac{2 k^-}{k^+ \qty[k^2 + i\varepsilon] [k^- + i\varepsilon] [k^- - i\varepsilon]  }
    e^{-i \kt \vdot \xt_{12}} 
    \\
    =&
  -2 g_s^2  \mu^{2\varepsilon}
     [V_1 T_{R_1}^a] \otimes [V_2 T_{R_2}^a]
    \int \frac{\dd[D-2]{\kt} \dd{k^+}}{(2\pi)^{D-1}}
    \frac{\theta(k^+)}{k^+ \kt^2}
    e^{-i \kt \vdot \xt_{12}}
\end{split}
\end{equation}
where we have used the notation $\xt_{ij}= \xt_i - \xt_j$, and
the gluon propagator in the light-cone gauge $A^+=0$ is given by
\begin{equation}
    \Pi^{\mu \nu}(k) = -g^{ \mu \nu} + \frac{n^\mu k^\nu + n^\nu k^\mu}{n \vdot k}
\end{equation}
Here we see that there are rapidity divergences from both $k^+ \to 0$ and $k^+ \to \infty$.
As mentioned before, for the soft gluons these are regulated with the substitution~\eqref{eq:symmetric_reg}:
\begin{equation}
\label{eq:kplus_soft_regulator}
    \int_0^\infty \frac{\dd{k^+}}{k^+} \mapsto \int_0^\infty \frac{\dd{k^+}}{k^+}
    \qty(  \frac{\nu}{\sqrt{2}\abs{k^z}})^{\eta}
    \mapsto
     \int_{-\infty}^\infty \dd{y} 
    \qty(\frac{\sqrt{2}\nu}{\abs{\kt}})^{\eta} e^{- \abs{y}\eta}
    =
    \frac{2}{\eta} \qty(\frac{\sqrt{2}\nu}{\abs{\kt}})^{\eta},
\end{equation}
where we have defined $\nu = \nu^-$ for simplicity.
For convenience, we will also rewrite:
\begin{equation}
\begin{split}
    &\int \frac{\dd[D-2]{\kt}}{(2\pi)^{D-2}}
    \frac{e^{-i \kt \vdot \xt_{12}}}{\kt^{2+\eta}}
    =
    \int \frac{\dd[D-2]{\kt} \dd[D-2]{\kt'}}{(2\pi)^{2(D-2)}}
    \dd[D-2]{\xt_3}
    \frac{\kt \vdot \kt'}{\abs{\kt}^{2+\eta/2} \abs{\kt'}^{2+\eta/2}}
    e^{-i \kt \vdot \xt_{13} -i \kt' \vdot \xt_{32}}
    \\
    =&
    \frac{4^{1-2\varepsilon-\eta/2}}{(4\pi)^{2-2\varepsilon}}
    \frac{\Gamma\qty(1-\varepsilon-\eta/4)^2}{\Gamma\qty(1+\eta/4)^2}
    \int \dd[D-2]{\xt_3} \frac{\xt_{13} \vdot \xt_{23}}{\abs{\xt_{13}}^{2-2\varepsilon-\eta/2} \abs{\xt_{23}}^{2-2\varepsilon-\eta/2}}
\end{split}
\end{equation}
which will turn out to be useful later when combining with the other diagrams.
This gives us the final result for Diagram~\ref{fig:soft_gluon_a}:
\begin{equation}
     F^{\ref{fig:soft_gluon_a}} =
   - \frac{ \as}{\pi^2}
     [V_1 T_{R_1}^a] \otimes [V_2 T_{R_2}^a]
    \int \dd[2]{\xt_3} \frac{\xt_{13} \vdot \xt_{23}}{\xt_{13}^{2} \xt_{23}^{2}}
    \qty[
    \frac{2}{\eta}
    +
    \log(
    \frac{2\nu^2 \abs{\xt_{13}} \abs{\xt_{23}}}{c_0^2}
    )
    +\order{\eta, \varepsilon}
    ]
\end{equation}
where $c_0 = 2 e^{-\gamma_E}$.
We have expanded the integrand around $\eta =0$ and $\varepsilon = 0 $, as it will turn out that we will only need the first terms in the expansion that are explicitly shown.
We also note that while the integral over $\xt_3$ contains IR divergences from the limit $\abs{\xt_3}\to \infty$, it will become finite once combined with other contributions.

The next diagram gives us:
\begin{equation}
\begin{split}
 F^{\ref{fig:soft_gluon_b}}   
=&
   (-ig_s \mu^\varepsilon)^2  
    [V_1 T_{R_1}^a] \otimes [T_{R_2}^b V_2 ]
   \int \frac{\dd[D]{k}}{(2\pi)^D}
    \frac{i\Pi^{-\mu}(k)}{ k^2 + i\varepsilon  }
   \int \frac{\dd[D]{k'}}{(2\pi)^D}
    \frac{i\Pi^{-\nu}(k')}{ k'^2 + i\varepsilon  }
 \\
 &\times
    \int_{-\infty}^0 \dd{x_1^+}
    e^{i k^- x_1^+ - i \kt \vdot \xt_1}
    \int_0^\infty \dd{x_2^+} e^{-i k'^- x_2^+
    + i \kt' \vdot \xt_2
    }
    \\
    &\times
    (-2) k^+ (2\pi) \delta( k^+ - k'^+ )
    \int \dd[D-2]{\xt_3}
    e^{- i \xt_3 \vdot (\kt'-\kt)}
    U^{ba}_3
    \\
=&
\frac{1}{\pi} g_s^2  \mu^{2\varepsilon}
  [V_1 T_{R_1}^a] \otimes [ T_{R_2}^b V_2]
    \int \frac{\dd[D-2]{\kt} \dd[D-2]{\kt'} }{(2\pi)^{2(D-2)}}
   \frac{ \kt \vdot \kt'}{\kt^2 \kt'^2}
   \\
   & \times
    \int \dd[D-2]{\xt_3} 
    e^{-i \kt \vdot \xt_{13} - i\kt' \vdot \xt_{32} 
    }
    U^{ba}_3
     \int_0^\infty \frac{\dd{k^+}}{k^+} 
        .
    \end{split}
\end{equation}
To add the rapidity regulator, we note that for the soft gluons the regulator is added at the level of the vertex, which results in the symmetric modification $\abs{\kt}^{-\eta} \mapsto  \qty(\abs{\kt} \abs{\kt'})^{-\eta/2}$ of Eq.~\eqref{eq:kplus_soft_regulator}.
The inclusion of the rapidity regulator then leads to:
\begin{equation}
\begin{split}
 F^{\ref{fig:soft_gluon_b}}   
=&
\frac{1}{\pi} g_s^2  \mu^{2\varepsilon}
  [V_1 T_{R_1}^a] \otimes [ T_{R_2}^b V_2]
    \int \frac{\dd[D-2]{\kt} \dd[D-2]{\kt'} }{(2\pi)^{2(D-2)}}
   \frac{ \kt \vdot \kt'}{\kt^2 \kt'^2}
   \\
   & \times
    \int \dd[D-2]{\xt_3} 
    e^{-i \kt \vdot \xt_{13} - i\kt' \vdot \xt_{32} 
    }
    U^{ba}_3
        \qty(\frac{2 \nu^2}{\abs{\kt} \abs{\kt'}})^{\eta/2}
    \int_{-\infty}^\infty \dd{y}
        e^{-\abs{y} \eta} \\
        =&
          \frac{1}{\pi} g_s^2  \mu^{2\varepsilon}
             [V_1 T_{R_1}^a] \otimes [T_{R_2}^b V_2 ]
    \int \dd[D-2]{\xt_3} 
    U^{ba}_3
    \times 
    \frac{4}{(4\pi)^{2-2\varepsilon}}
    \frac{\xt_{13} \vdot \xt_{23}}{
    \xt_{13}^2 \xt_{23}^2
    }
    \\
    & \times
    \qty(
    \frac{16}{\xt_{13}^2 \xt_{23}^2}
    )^{-\varepsilon - \eta/4}
    \frac{
    \Gamma( 1-\varepsilon -  \eta/4 )^2
    }{
    \Gamma( 1 + \eta/4 )^2
    }
    \times 
    \frac{2}{\eta}
    ( 2\nu^2)^{ \eta/2}
    \\
    =
    &
             \frac{\as}{\pi^2} 
             [V_1 T_{R_1}^a] \otimes [T_{R_2}^b V_2 ]
    \int \dd[2]{\xt_3} 
    U^{ba}_3
    \times 
    \frac{\xt_{13} \vdot \xt_{23}}{
    \xt_{13}^2 \xt_{23}^2
    }
    \qty[
    \frac{2}{\eta} 
    +
    \log(
    \frac{2\nu^2 \abs{\xt_{13}} \abs{\xt_{23}}}{c_0^2}
    )
    +\order{\eta, \varepsilon}
    ].
    \end{split}
\end{equation}
Diagram~\ref{fig:soft_gluon_c} can be derived from this one by setting $\xt_2 \to \xt_1$ and working out the color algebra:
\begin{equation}
 F^{\ref{fig:soft_gluon_c}}   
 =
      \frac{\as}{\pi^2} 
             [T_{R_1}^b V_1 T_{R_1}^a] \otimes V_2 
    \int \dd[2]{\xt_3} 
    U^{ba}_3
    \times 
    \frac{1}{
    \xt_{13}^2 
    }
    \qty[
    \frac{2}{\eta} 
    +
    \log(
    \frac{2\nu^2 \xt_{13}^2}{c_0^2}
    )
    +\order{\eta, \varepsilon}
    ].
\end{equation}

The previous diagrams contain both IR divergences ($\abs{\xt_3} \to \infty$) and UV divergences ($\xt_{13} \to 0$ or $\xt_{23} \to 0$).
It turns out that these cancel after including self-energy diagrams for the incoming and outgoing particles.
While such diagrams are zero in dimensional regularization, they help us to keep track of the IR and UV divergences systematically.
The self-energy diagrams can be thought of as individual Feynman diagrams like Diagram~\ref{fig:soft_gluon_d}, with an additional factor $1/2$ according to the LSZ theorem.
The result for Diagram~\ref{fig:soft_gluon_d} can be read from Diagram~\ref{fig:soft_gluon_a} as:
\begin{equation}
\begin{split}
    F^{\ref{fig:soft_gluon_d}} &=
    \frac{1}{2} \times 
 \qty( -  \frac{ \as}{\pi^2})
     [V_1  T_{R_1}^a T_{R_1}^a] \otimes V_2
    \int \dd[2]{\xt_3} \frac{1}{\xt_{13}^{2}}
    \qty[
    \frac{2}{\eta}
    +
    \log(
    \frac{2\nu^2 \xt_{13}^2}{c_0^2}
    )
    +\order{\eta, \varepsilon}
    ]
    \\
    &=
    \frac{1}{2} \times 
 \qty( -  \frac{ \as}{\pi^2})
     [ T_{R_1}^a T_{R_1}^a V_1 ] \otimes V_2
    \int \dd[2]{\xt_3} \frac{1}{\xt_{13}^{2}}
    \qty[
    \frac{2}{\eta}
    +
    \log(
    \frac{2\nu^2 \xt_{13}^2}{c_0^2}
    )
    +\order{\eta, \varepsilon}
    ],
\end{split}
\end{equation}
where in the last line we have rewritten this to correspond to the self-energy diagram for an outgoing Wilson line.
This has been done by using the identity
\begin{equation}
    T^a_{R} T^a_{R} = C_{R}
\end{equation}
where $C_{R}$ is the quadratic Casimir operator for the representation $R$.

We are now ready to combine the contribution from all of the NLO diagrams.
To do this,
it is useful to define the following Lie derivatives~\cite{Weigert:2005us}:
\begin{align}
    L^a_i V_j &= \delta^{(2)}(\xt_i - \xt_j) \qty[T_{R_j}^a V_j ],
    \\
    R^a_i V_j &=  \delta^{(2)}(\xt_i - \xt_j)  \qty[ V_j T_{R_j}^a].
\end{align}
These operators satisfy modified versions of the $\mathfrak{su}(\nc)$ Lie algebra:
\begin{align}
    [L^a_i, L^b_j] &= -\delta^{(2)}(\xt_i - \xt_j) \times i f^{abc} L^c_j,
    \\
    [R^a_i, R^b_j] &= \delta^{(2)}(\xt_i - \xt_j) \times i f^{abc} R^c_j,
    \\
    [L^a_i, R^b_j] &= 0.
\end{align}
The purpose of this notation becomes clear once we notice that the contributions from the diagrams in Fig.~\ref{fig:soft_gluons} can be written in the following way:
\begin{align}
    F^{\ref{fig:soft_gluon_a}} &=
     - \frac{\as}{\pi^2}
    \int \dd[2]{\xt_A}\dd[2]{\xt_B}\dd[2]{\xt_C} 
  \mathcal{K}_{ABC}
  \times
  \qty[
  R^a_A
  V_1
  ]
  \otimes
  \qty[
  R^a_B
  V_2
  ]
    \\
    F^{\ref{fig:soft_gluon_b}} &=
 +    \frac{\as}{\pi^2}
    \int \dd[2]{\xt_A}\dd[2]{\xt_B}\dd[2]{\xt_C} 
  \mathcal{K}_{ABC}
  \times
  U_C^{ba}
  \qty[
  R^a_A
  V_1
  ]
  \otimes
  \qty[
  L^b_B
  V_2
  ]
    \\
    F^{\ref{fig:soft_gluon_c}} &=
   + \frac{\as}{\pi^2}
    \int \dd[2]{\xt_A}\dd[2]{\xt_B}\dd[2]{\xt_C} 
  \mathcal{K}_{ABC}
  \times
  U_C^{ba}
  \qty[
  L^b_A R^a_B
  V_1
  ]
  \otimes
  V_2
    \\
    F^{\ref{fig:soft_gluon_d}} &=
    - \frac{\as}{2\pi^2}
    \int \dd[2]{\xt_A}\dd[2]{\xt_B}\dd[2]{\xt_C} 
  \mathcal{K}_{ABC}
  \times
  \qty[
  R^a_A R^a_B
  V_1
  ]
  \otimes
  V_2
  ,
\end{align}
where we have defined
\begin{equation}
    \mathcal{K}_{ABC} = 
    \frac{\xt_{AC} \vdot \xt_{BC}}{\xt_{AC}^2 \xt_{BC}^2}
     \qty[
    \frac{2}{\eta} 
    +
    \log(
    \frac{2\nu^2 \abs{\xt_{AC}} \abs{\xt_{BC}}}{c_0^2}
    )
    ].
\end{equation}
Considering now all of the relevant diagrams at NLO,
we can combine them into the following compact notation:
\begin{equation}
    F = \Hsoft \qty[ V_1 \otimes V_2],
\end{equation}
where
\begin{equation}
    \Hsoft 
    =
   - \frac{\as}{2\pi^2}
    \int \dd[2]{\xt_A}\dd[2]{\xt_B}\dd[2]{\xt_C} 
  \mathcal{K}_{ABC}
    \mathcal{D}^2_{ABC},
\end{equation}
and we have defined the second-order Lie derivative operator
\begin{equation}
\label{eq:D2_derivative}
       \mathcal{D}_{ABC}^2
       =
    \qty[
    L_A^a L_B^a + R_A^a R_B^a
    - U^{ba}_C
    \qty(L_A^b R_B^a +  L_B^b R_A^a )
    ].
\end{equation}
This acts on the product $V_1 \otimes V_2$ using the Leibniz rule for derivatives.

One major advantage of writing the soft gluon contribution in terms of the Lie derivatives is that this allows us to generalize our calculation to a process with arbitrary color flow.
It turns out that the soft gluon operator $\Hsoft$ is completely general, in the sense that if the Wilson-line correlator at LO is given by $\mathcal{O}$, then the NLO contribution from soft gluons is simply $\Hsoft \mathcal{O}$.
This can be seen by considering all of the possible Feynman diagrams and
realizing that the Lie derivatives acting on the Wilson lines correspond exactly to the endpoints for attaching the soft gluons to the Wilson lines:
The Lie derivatives $R^a$ attach soft gluons \textit{before} the shockwave, whereas the Lie derivatives $L^a$ attach soft gluons \textit{after} the shockwave.
Additionally, for soft gluons having endpoints on separate sides of the shockwave, we need to also add the Wilson line $U^{ba}_C$ corresponding to the gluon propagating through the shockwave; such contributions are given by the mixed terms $L_A^b R_B^a$ and $L_B^b R_A^a$.
Thus, we see that the operator $\Hsoft$ directly generalizes beyond the case of two Wilson lines.
This is also expected from its connection to the JIMWLK Hamiltonian, as only the kernel $\mathcal{K}_{ABC}$ is different.

Let us now comment on how the IR and UV divergences generically vanish for physical observables,
which follows the same argument as for the JIMWLK evolution of Wilson-line correlators~\cite{Hatta:2005as}.
For IR divergences, the argument follows from the fact that for gauge-invariant quantities (such as a cross section) we cannot have open color indices.
This means that a generic structure that can appear in gauge-invariant observables is
\begin{equation}
    M^{A_1 \ldots A_n}_{+\infty}
    \times
    M^{B_1 \ldots B_n}_{-\infty}
    \times
    \qty[V^{A_1 B_1}_1 \times \ldots \times V_n^{A_n B_n}],
\end{equation}
where the coefficient matrices $M_{+\infty}$ and $M_{-\infty}$ have to satisfy
\begin{align}
    M^{A_1 \ldots A_n}_{+\infty}
    &=
    M^{A'_1 \ldots A'_n}_{+\infty}
    \times
    \qty[S^{A_1' A_1}_{R_1} \times \ldots \times S^{A_n' A_n}_{R_n}]
    \\
    M^{B_1 \ldots B_n}_{-\infty}
    &= 
    M^{B'_1 \ldots B'_n}_{-\infty}
\times
    \qty[\qty(S^{B_1 B_1'}_{R_1})^{-1} \times \ldots \times \qty(S^{B_n B_n'}_{R_n})^{-1}]
\end{align}
for an arbitrary gauge transformation
\begin{equation}
    S^{A' A}_{R} = \qty[e^{i \theta^a T^a_R }]_{A' A},
\end{equation}
which is characterized by the $\mathfrak{su}(\nc)$ Lie algebra coefficients $\theta^a$.
By considering an infinitesimal gauge transformation ($\abs{\theta^a} \ll 1$), we find the following conditions for the coefficient matrices:
\begin{align}
\label{eq:Mplus}
&M^{A_1' A_2 \ldots A_n}_{+\infty} \qty[T_{R_1}^a]_{A_1' A_1}
+
\ldots
+
M^{A_1 \ldots A_{n-1} A_n'}_{+\infty} \qty[T_{R_n}^a]_{A_n' A_n}
= 0,
\\
\label{eq:Mminus}
&M^{B_1' B_2 \ldots B_n}_{-\infty} \qty[T_{R_1}^a]_{B_1' B_1}
+
\ldots
+
M^{B_1 \ldots B_{n-1} B_n'}_{-\infty} \qty[T_{R_n}^a]_{B_n' B_n}
= 0
    .
\end{align}
As an illustrative example, we can consider a dipole ($q \bar q$) or tripole ($q \bar q g$) singlet state crossing the shockwave. 
In the dipole case, the Wilson-line correlator is given by $\mathcal{O} = 
\Tr[V_1 V_2^\dag]$, which leads to
\begin{align}
M^{ij}_{+\infty} &= M^{ij}_{-\infty} = \delta^{ij}
&
& \Rightarrow
&
    \delta_{ik} t^a_{kj} - \delta_{kj} t^a_{ik}  &= 0.
\end{align}
Similarly, for the tripole we have $\mathcal{O} = 
\Tr[V_1 t^a V_2^\dag t^b]
U_3^{ba}$
and thus
\begin{align}
    M^{ij a}_{+\infty} &= M^{ji a}_{-\infty} = t^a_{ij}
&
& \Rightarrow
&
    t^b_{ik} t^a_{kj} - t^b_{kj} t^a_{ik} + t^c_{ij} (- i f^{acb}) &=0.
\end{align}
These conditions are satisfied identically as expected.

The conditions~\eqref{eq:Mplus} and \eqref{eq:Mminus} allow us to combine cross-term diagrams with self-energy diagrams corresponding to the endpoints of the soft gluon line; for example, Diagram~\ref{fig:soft_gluon_a} can be combined with self-energy diagrams for the incoming Wilson lines, giving us the combination
\begin{equation}
\mathcal{K}_{ABC} - \frac{1}{2} \mathcal{K}_{AAC} - \frac{1}{2} \mathcal{K}_{BBC},
\end{equation}
which is finite in the IR-limit $\abs{\xt_C} \to \infty$.
In a similar way, we can combine cross-term and self-energy diagrams corresponding to the case where the gluon crosses the shockwave.
This trick allows us to 
make the replacement $\mathcal{K}_{ABC} \mapsto 
\mathcal{K}_{ABC} - \frac{1}{2} \mathcal{K}_{AAC} - \frac{1}{2} \mathcal{K}_{BBC}
\equiv
- \frac{1}{2} \mathcal{K}'_{ABC} $ in $\Hsoft$, where
\begin{equation}
\label{eq:crossterm_self-energy}
\begin{split}
\mathcal{K}'_{ABC} 
=&
      \frac{\xt_{AB}^2}{\xt_{AC}^2 \xt_{BC}^2}
     \qty[
    \frac{2}{\eta} 
    +
    \log(
    \frac{2\nu^2 \abs{\xt_{AC}} \abs{\xt_{BC}}}{c_0^2}
    )
    - \frac{\xt_{AC}^2 - \xt_{BC}^2}{\xt_{AB}^2} \log(
    \frac{\abs{\xt_{AC}}}{\abs{\xt_{BC}}}
    )
    ].
\end{split}    
\end{equation}

The kernel~\eqref{eq:crossterm_self-energy} is still, however, UV divergent in the limits $\xt_C \to \xt_A$ and $\xt_C \to \xt_B$.
These divergences cancel when we combine the different contributions together, i.e. the case where a gluon does and does not cross the shockwave.
This can be seen by using the identities:
\begin{equation}
    [V_1  T_{R_1}^a T_{R_1}^a]
    =   [T_{R_1}^a T_{R_1}^a V_1]
    = [T_{R_1}^b  V_1 T_{R_1}^a] \times U^{ba}_1,
\end{equation}
from which it follows that
\begin{equation}
    F^{\ref{fig:soft_gluon_d}}
    +
    F^{\ref{fig:soft_gluon_c}}
    +
    F^{\ref{fig:soft_gluon_d}}
\end{equation}
is UV finite, where we have taken into account the contributions $F^{\ref{fig:soft_gluon_d}}$ for both the initial and final state self-energy diagrams.
This can be made manifest by using the identity
\begin{equation}
    R_i^a = U_i^{ba} L^b_i = \qty[U^\dag_i]^{ab} L^b_i,
\end{equation}
which allows us to rewrite
\begin{equation}
\label{eq:D2_derivative_v2}
\mathcal{D}^2_{ABC}
    =
        \qty[
    1 +  U_A U_B^\dag
    - U_A  U_C^\dag -  U_C U_B^\dag
    ]^{ab}
     L_A^a  L_B^b.
\end{equation}
It is now easy to see that $
\mathcal{D}^2_{ABC} \to 0$ when $\xt_C \to \xt_A$ or $\xt_C \to \xt_B$.
In general, this form is preferred over Eq.~\eqref{eq:D2_derivative} as it makes the UV finiteness explicit and generally results in a simpler evaluation of the Lie derivatives.

In total, we can then rewrite the soft gluon operator as
\begin{equation}
\Hsoft
    =
   \frac{\as}{4\pi^2}
    \int \dd[2]{\xt_A}\dd[2]{\xt_B}\dd[2]{\xt_C} \mathcal{K}_{ABC}'
\mathcal{D}^2_{ABC}
    ,
\end{equation}
with $\mathcal{D}^2_{ABC}$ given in Eq.~\eqref{eq:D2_derivative_v2}.
This form is manifestly IR and UV finite, which is expected as the soft gluons should not affect divergences regulated by dimensional regularization.

Finally, it is useful to separate divergent and finite parts of the soft gluon operator by writing
\begin{equation}
    \Hsoft = -\frac{2}{\eta} \mathcal{H}^\eta - \mathcal{H}^\nu.
\end{equation}
The pole term is related to the JIMWLK evolution of the Wilson lines, as can be seen by noting that $\mathcal{H}^\eta$ is exactly the JIMWLK Hamiltonian:
\begin{equation}
\mathcal{H}^\eta
    =
    -
   \frac{\as}{4\pi^2}
     \int \dd[2]{\xt_A}\dd[2]{\xt_B}\dd[2]{\xt_C}
     K_{ABC}
\mathcal{D}^2_{ABC},
\end{equation}
where
\begin{equation}
       K_{ABC}  = 
     \frac{\xt_{AB}^2}{\xt_{AC}^2 \xt_{BC}^2}.
\end{equation}
The finite term $\mathcal{H}^\nu$ is new, and corresponds to the difference between the projectile and target rapidity schemes.
It can be understood as an operator for the scheme dependence of the Wilson-line correlators.
The corresponding \textit{shift operator} $\mathcal{H}^\nu$ is given by
\begin{equation}
\label{eq:shift_operator}
\mathcal{H}^\nu
    =
    -
   \frac{\as}{4\pi^2}
  \int \dd[2]{\xt_A}\dd[2]{\xt_B}\dd[2]{\xt_C}
      \widetilde K_{ABC}
\mathcal{D}^2_{ABC}
    ,
\end{equation}
where
\begin{equation}
 \widetilde K_{ABC}
    =
    K_{ABC}
    \mathcal{F}_{ABC}
\end{equation}
and
\begin{equation}
       \mathcal{F}_{ABC}
       =
     \log(
    \frac{2\nu^2 \abs{\xt_{AC}} \abs{\xt_{BC}}}{c_0^2}
    )
    - \frac{\xt_{AC}^2 - \xt_{BC}^2}{\xt_{AB}^2} \log(
    \frac{\abs{\xt_{AC}}}{\abs{\xt_{BC}}}
    ).
\end{equation}
The exact relation of these operators to the evolution and the renormalization will be discussed further in the next Section.

\section{Scale dependence of Wilson-line correlators}
\label{sec:renormalization}

The main advantage of this approach with the soft gluons is that when the shift to the Wilson-line correlator has been computed once, it can be applied to any process where this correlator appears.
This means that it is possible to change from a projectile rapidity regulator to a target rapidity regulator by simply shifting the Wilson-line correlator.
Applying the shift directly to the Wilson-line correlators provides a very efficient way for promoting existing results, calculated in terms of the projectile rapidity, to the more natural target-rapidity regulator.

Besides introducing additional finite parts, the target rapidity shift also naturally changes the rapidity scale where the Wilson-line correlator is evaluated.
In general,
when
using the projectile rapidity regulator~\eqref{eq:projectile_reg}, the rapidity divergences appear in the general form
\begin{equation}
\label{eq:general_divergence}
   \mathcal{O}^{(0)} + \qty[\frac{1}{\eta} +  \log\qty(\frac{\nu}{q^+})] \mathcal{H}^\eta \mathcal{O}^{(0)}.
\end{equation}
Here, $q^+$ is the characteristic plus-momentum scale of the projectile, e.g. the photon plus-momentum for a DIS process.
A natural way to renormalize the Wilson-line correlator then is to absorb the rapidity divergence into the renormalized operator~\cite{Altinoluk:2025tms,Altinoluk:2026oit}
\begin{equation}
\label{eq:MSP}
    \mathcal{O}_P \equiv
    \mathcal{O}^{(0)} + \frac{1}{\eta} \qty(\frac{\nu}{\nu_F^+})^\eta \mathcal{H}^\eta \mathcal{O}_P,
\end{equation}
which introduces the dependence on the rapidity factorization scale $\nu_F^+$ to the Wilson-line correlator $\mathcal{O}_P$.
From this equation it is also clear that the renormalized operator $\mathcal{O}_P$ satisfies the expected JIMWLK evolution:
\begin{equation}
\label{eq:projectile_JIMWLK}
    \frac{\partial}{\partial \log \nu_F^+}  \mathcal{O}_P = -\mathcal{H}^\eta \mathcal{O}_P.
\end{equation}

In practice, the Wilson-line operators enter cross sections through their average over
the color fields of the target, which we denote by
\begin{equation}
    \expval{\mathcal O}_{P,T} \equiv \int [\mathcal{D}U]\, W_{P,T}[U]\, \mathcal O[U],
\end{equation}
where the weight functional $W_{P}$ ($W_{T}$) is renormalized in the projectile (target)
rapidity scheme. The renormalization~\eqref{eq:MSP} and the evolution~\eqref{eq:projectile_JIMWLK}
are then understood as statements about $\expval{\cdots}_P$, with the JIMWLK operator acting on the
full functional inside the average, $\partial/\partial {\log \nu_F^+} \expval{\mathcal{O}}_P = -\expval{\mathcal H^\eta \mathcal{O}}_P$.
In this sense, the renormalized operator should be understood to mean $\mathcal{O}_P \equiv \expval{\mathcal{O}}_P$.

However, the factorization scale $\nu_F^+$ still transforms as a plus momentum and therefore depends on the choice of frame.
It is more natural to connect it to some scale in the target, such as the momentum $P^+ = m^2/ (2P^-)$ by writing $\nu_F^+ = m^2/ (2 x_F P^-)$, where $m$ is the mass of the target and $x_F$ now has the interpretation of an ``$x$-factorization scale''.
This factorization scale should be chosen to minimize the logarithms that appear at higher orders, which generally have the structure
\begin{equation}
    \log( \frac{q^+}{\nu_F^+} )
    =
    \log( \frac{2 q^+ P^- x_F}{m^2} ),
\end{equation}
where $q^+$ is a characteristic plus momentum of the projectile.
For example, in DIS this would correspond to the plus momentum of the photon, and therefore the appropriate choice of $x_F$ is given by
\begin{equation}
    x_F = \frac{m^2}{2q^+ P^-} = \frac{m^2}{Q^2} \xbj,
\end{equation}
where $\xbj$ is the standard Bjorken $x$-variable and $Q^2$ the photon virtuality.
We now see explicitly the main problem of choosing a projectile rapidity regulator:
instead of the expected factorization scale $\xbj$,  the choice minimizing the logarithms depends on the target mass $m^2$
which is very unnatural, as the energy scale of the rapidity logarithms should be set by the hard scale of the process~\cite{Salam:1998tj,Ciafaloni:2003rd,Fadin:1998py}, and the corresponding evolution variable is the target rapidity $\log(1/\xbj)$~\cite{Beuf:2014uia,Ducloue:2019ezk}.

Let us now consider how the target rapidity shift fixes this issue.
The relevant part of the soft gluon operator is given by
\begin{equation}
\Hsoft \mathcal{O}^{(0)} =- \qty[ \frac{2}{\eta} + \log( \frac{2\nu^2 \xt^2}{c_0^2}) ] \mathcal{H}^\eta \mathcal{O}^{(0)} + \text{(finite $\nu$-independent terms)},
\end{equation} 
where $\xt^2$ is some combination of the relevant transverse coordinates of the Wilson-line correlator $\mathcal{O}$ that we have included here to make the logarithm dimensionless.
Adding this contribution to Eq.~\eqref{eq:general_divergence} then changes the divergence structure to be
\begin{equation}
    \mathcal{O}^{(0)} - \qty[\frac{1}{\eta} +  \log\qty(\frac{2\nu q^+ \xt^2}{c_0^2})] \mathcal{H}^\eta \mathcal{O}^{(0)}.
\end{equation}
Analogously to the projectile rapidity case, we can again absorb the divergence into the bare Wilson-line correlator to define the renormalized operator:
\begin{equation}
\label{eq:MST}
    \mathcal{O}_T \equiv
    \mathcal{O}^{(0)} - \frac{1}{\eta} \qty(\frac{\nu}{\nu_F^-})^\eta \mathcal{H}^\eta \mathcal{O}_T
\end{equation}
that now depends on the target rapidity factorization scale $\nu_F^-$.
We note that now the LL evolution of the target-rapidity renormalized operator $\mathcal{O}_T$ is given by
\begin{equation}
\label{eq:target_JIMWLK}
    \frac{\partial}{\partial \log 1/\nu_F^-} \mathcal{O}_T
=
-
\mathcal{H}^\eta \mathcal{O}_T,
\end{equation}
such that the JIMWLK evolution is satisfied as expected.

Analogously to the projectile rapidity case, we can rewrite $\nu_F^- = x_F P^-$ such that the logarithms that appear in the full calculation now have the form
\begin{equation}
    \log\qty(\frac{2\nu_F^- q^+ \xt^2}{c_0^2}) = \log\qty(\frac{2x_F P^- q^+ \xt^2}{c_0^2}).
\end{equation}
Turning again to inclusive DIS as an example, the characteristic transverse coordinates are given by $\xt^2 \sim c_0^2/Q^2$.
The logarithms are then minimized by the choice
\begin{equation}
    x_F = \frac{Q^2}{2 P^- q^+} = \xbj,
\end{equation}
which is the expected rapidity factorization scale.
This way, we can see explicitly how the soft gluons remedy the unnatural projectile rapidity regulator and give rise to logarithms in terms of the target rapidity.

From this discussion, we also see how we can easily use the existing results, written in terms of the projectile rapidity, to get the desired results in terms of the target rapidity regulator.
The divergent $\eta$-pole in $\Hsoft$ only changes the sign of the JIMWLK evolution after renormalization, and as such the relevant part of the soft gluons is given by the shift operator $\mathcal{H}^\nu$.
As the full cross section cannot depend on the regularization scheme, we see that the Wilson-line correlators in the target and projectile rapidity schemes have to be connected through the shift operator.
This gives us the relation
\begin{equation}
\label{eq:scheme_diff}
   \mathcal{O}_T - \mathcal{O}_P  =   \mathcal{H}^\nu {\mathcal{O}}_P.
\end{equation}
This relation makes changing from the projectile to target rapidity regulator simple, as we only have to calculate the action of the shift operator on the Wilson-line correlator.

In practice, instead of the projectile rapidity regulator in Eq.~\eqref{eq:projectile_reg}, most of the existing NLO results in the shockwave limit have been derived using a cutoff regulator such that the gluon's longitudinal momentum fraction is bounded by $z_g > \zmin$, and in the final result the rapidity divergence is subtracted by identifying a factorization scale $z_F = \zmin$.
It is expected that the final result can then be related to the projectile $\eta$-regulator by writing
\begin{equation}
    z_F = \nu_F^+ / q^+,
\end{equation}
where $q^+$ is the plus momentum of the projectile~\cite{Altinoluk:2025tms,Altinoluk:2026oit}.

\section{Shift for 2-point and 4-point Wilson-line correlators}
\label{sec:Wilson-line-shift}

Let us now calculate the difference in the projectile and target rapidity schemes for the simplest Wilson-line correlators, as given by Eq.~\eqref{eq:scheme_diff}.
Throughout this Section, we will consider the Wilson lines $V$ to be in the fundamental representation.

\subsection{Dipole}

The simplest Wilson-line correlator that appears in physical observables is the dipole operator
\begin{equation}
    S_{12} = \frac{1}{\nc} \Tr[ V_1 V^\dag_2 ].
\end{equation}
We first note that
\begin{equation}
\int
\dd[2]{\xt_A}\dd[2]{\xt_B} 
\widetilde K_{ABC}
\mathcal{D}^2_{ABC}
     S_{12}
     = 
  -2  \nc
  \widetilde K_{12C}
     \qty[S_{12} - S_{1C} S_{C2}]
\end{equation}
where we recognize the familiar Wilson-line structure for the BK equation~\cite{Balitsky:1995ub,Kovchegov:1999yj}.
We then immediately find
\begin{equation}
\label{eq:dipole_shift}
    \expval{S_{12}}_T 
    -
    \expval{S_{12}}_P
    = 
    \expval{  \mathcal{H}^\nu S_{12}}_P 
    = 
     \frac{\as \nc}{2\pi^2}
    \int \dd[2]{\xt_C} 
     \widetilde K_{12C}
    \expval{
    S_{12}
    -
    S_{1C}
    S_{C2}
    }_P .
\end{equation}
This result can be explicitly checked by comparing the shift for the dipole correlator, Eq.~\eqref{eq:dipole_shift}, to Refs.~\cite{Altinoluk:2025tms,Altinoluk:2026oit} where the DIS structure functions were computed at NLO using both a projectile and target rapidity regulator.
As can be verified, the shift in the dipole correlator amounts \textit{exactly} to the difference between these two regulator schemes.
This is expected, since the rapidity regulator scheme can only affect parts that require rapidity regulation, which in this case is given by the dipole correlator.
Additionally, this shift has been derived in Ref.~\cite{Boussarie:2025mzh} up to a rescaling of the scale $\nu$.

\subsection{Quadrupole}

Let us then consider the quadrupole operator
\begin{equation}
    S_{1234} \equiv \frac{1}{\nc} \Tr[ V_1 V_2^\dag V_3 V_4^\dag].
\end{equation}
Applying the shift operator, and neglecting terms suppressed by $1/\nc^2$, a direct calculation gives:
\begin{equation}
\begin{split}
\expval{S_{1234}}_T
    -
    \expval{S_{1234}}_P
    \\
    =
    \frac{\as \nc}{4\pi^2}
    \int \dd[2]{\xt_C}
  \times  \Bigl\{
    &
\widetilde K_{12C}
\expval{
S_{1234} + S_{12} S_{34} 
- S_{1C} S_{C234} - S_{C2} S_{1C34}
}_P
\\
+&\widetilde K_{34C}
\expval{
S_{1234} + S_{12} S_{34} 
- S_{3C} S_{12C4} - S_{C4} S_{123C}
}_P
\\
+&\widetilde K_{14C}
\expval{
S_{1234} + S_{14} S_{32} 
- S_{1C} S_{C234} - S_{C4} S_{123C}
}_P
\\
+&\widetilde K_{32C}
\expval{
S_{1234} + S_{14} S_{32} 
- S_{3C} S_{12C4} - S_{C2} S_{1C34}
}_P
\\
-&\widetilde K_{13C}
\expval{
S_{14} S_{32} + S_{12} S_{34} - S_{C4} S_{123C} - S_{C2} S_{1C34}
}_P
\\
-&\widetilde K_{24C}
\expval{
S_{14} S_{32} + S_{12} S_{34} - S_{1C} S_{C234} - S_{3C} S_{12C4}
}_P
    \Bigr\}.
\end{split}
\end{equation}
From this, we can also study the shift of the Weizsäcker--Williams (WW) type gluon distribution.
The relevant Wilson-line operator can be written as
\begin{equation}
    \partial^i_1 \partial^j_3 S_{1 \bar 1 3 \bar 3},
\end{equation}
where it is understood that the limits $\xt_{\bar 1} \to \xt_1$ and $\xt_{\bar 3} \to \xt_3$ are taken after operating with the derivatives.
This 
leads to the shift
\begin{equation}
\begin{split}
      &\partial^i_1 \partial^j_3 \qty[ \expval{S_{1 \bar 1 3 \bar 3}}_T -\expval{S_{1 \bar 1 3 \bar 3}}_P ]
   \\
   =
      &
      \frac{\as \nc}{4\pi^2} 
      \int \dd[2]{\xt_C}
      \Bigl\{
2 \widetilde K_{13C}
\partial^i_1 \partial^j_3 \expval{S_{1 \bar 1 3 \bar 3}}_P
+ \qty[\partial^i_1 \partial^j_3 \widetilde K_{13C}]
\expval{
S_{3C} S_{C3} + S_{1C} S_{C1} - 1 - S_{13} S_{31}
}_P
\\
&+
\partial^i_1 \qty[\widetilde K_{13C}]
\partial^j_3
\expval{
S_{C1} S_{1C3 \bar 3} - S_{1C} S_{C13 \bar 3}
}_P
+
\partial^j_3 \qty[\widetilde K_{13C}]
\partial^i_1
\expval{
S_{C3} S_{1\bar 1 3C} - S_{3C} S_{1 \bar 1 C3}
}_P
      \Bigr\}.
\end{split}
\end{equation}
Note that by substituting $\widetilde K_{ABC} \to - K_{ABC}$, the right-hand side agrees with the large-$\nc$ limit of the JIMWLK equation for the WW distribution~\cite{Dominguez:2011wm,Dominguez:2011gc}.
This is expected based on the similarities between the JIMWLK operator $\mathcal{H}^\eta$ and the shift operator $\mathcal{H}^\nu$.

\section{Target rapidity JIMWLK}
\label{sec:JIMWLK}

The shift operator $\mathcal{H}^\nu$ also allows us to consider differences between the evolution derived in the target and projectile schemes.
As the LL evolution is already suppressed by $\as$, the scheme dependence only starts to appear at the NLL level.

To derive the target-rapidity evolution, it is convenient to keep the two
factorization scales ($\nu^+$ and $\nu^-$) separate. Since the $\nu$-dependence of the shift operator
enters only through $\log(\nu^2)\,\mathcal H^\eta$, the scheme relation
\eqref{eq:scheme_diff} generalizes to
\begin{equation}
\label{eq:scheme_diff_general}
    \expval{\mathcal O}_T(\nu^-) = \expval{\qty[1+\mathcal H^\nu(\nu^+\nu^-)]\mathcal O}_P(\nu^+),
\end{equation}
where $\mathcal H^\nu(\nu^+\nu^-)$ denotes the shift operator~\eqref{eq:shift_operator}
with $2\nu^2 \mapsto 2\nu^+\nu^-$, making its boost invariance manifest.
We now compare the two schemes at the same rapidity by fixing
$\nu^+\nu^- = \nu_0^2$ and introducing $Y = \log(\nu^+/\nu_0) = \log(\nu_0/\nu^-)$.
The scheme transformation $Z \equiv 1 + \mathcal H^\nu(\nu_0^2)$ is then independent
of $Y$, since by boost invariance $Z$ can depend on the rapidity scales only through the product $\nu^+\nu^-$, and using the projectile JIMWLK evolution
$\partial_Y \expval{\mathcal{O}}_P = -\expval{\mathcal H_P \mathcal{O}}_P$ for an arbitrary correlator $\mathcal{O}$,
we find
\begin{equation}
    \frac{\partial}{\partial Y}\expval{\mathcal O}_T
    =
    \frac{\partial}{\partial Y}\expval{Z \mathcal O}_P
    =
    -\expval{\mathcal H_P Z \mathcal O}_P
    = -\expval{Z^{-1}\mathcal H_P Z\, \mathcal O}_T 
    \equiv 
    -\expval{\mathcal{H}_T \mathcal O}_T 
    .
\end{equation}
The target-rapidity JIMWLK operator $\mathcal{H}_T$ is therefore given by a similarity transformation
of the projectile one,
\begin{equation}
\label{eq:target_JIMWLK_NLL}
    \mathcal H_T = (1+\mathcal H^\nu)^{-1}\,\mathcal H_P \,(1+\mathcal H^\nu)
    = \mathcal H_P - \qty[\mathcal H^\nu, \mathcal H^\eta] + \order{\as^3}.
\end{equation}
The result is independent of the reference scale $\nu_0$: changing $\nu_0$ shifts
$\mathcal H^\nu$ by a multiple of $\mathcal H^\eta$, which commutes with $\mathcal H^\eta$.
Likewise, the unknown $\order{\as^2}$ part of $Z$ is $Y$-independent and does not
contribute at NLL accuracy.
With Eq.~\eqref{eq:target_JIMWLK_NLL}, we can then use the NLL projectile-rapidity JIMWLK operator $\mathcal{H}_P$~\cite{Balitsky:2013fea,Kovner:2013ona,Kovner:2014lca} to calculate the target-rapidity evolution.

\subsection{NLO BK with target rapidity}

Let us now consider how the correction to the scheme dependence affects the BK evolution.
By applying the target rapidity JIMWLK, we immediately find
\begin{equation}
    \frac{\partial}{\partial Y} \expval{S_{12}}_T
=
\expval{-\mathcal{H}_P S_{12}}_T
+
\expval{[\mathcal{H}^\nu, \mathcal{H}^\eta] S_{12}}_T,
\end{equation}
where the first term is the standard projectile rapidity BK.
To calculate the second term, we work in the large-$\nc$ limit where we note that the JIMWLK and shift operators act independently on separate dipoles, such that:
\begin{equation}
    \expval{\mathcal{H}^\eta S_{12} S_{34}}
    = 
    \expval{[\mathcal{H}^\eta S_{12}] S_{34}}
    +
    \expval{ S_{12} [\mathcal{H}^\eta S_{34}]}
    + \order{\frac{1}{\nc^2}}.
\end{equation}
With this observation,  a direct calculation yields:
\begin{equation}
\begin{split}
&\expval{[\mathcal{H}^\nu, \mathcal{H}^\eta] S_{12}}
=
\qty( \frac{\as \nc}{2\pi^2} )^2
\int \dd[2]{\xt_3} \dd[2]{\xt_4}
K_{123} 
\Biggl\{
 K_{124}
\qty[ \mathcal{F}_{124} - \mathcal{F}_{123} ]
\expval{  S_{12}- S_{14} S_{42} }
\\
&
-
 K_{134}
\qty[ \mathcal{F}_{134} - \mathcal{F}_{123} ]
\expval{[ S_{13} -S_{14} S_{43}  ] S_{32}}
-
K_{324}
\qty[ \mathcal{F}_{324} - \mathcal{F}_{123} ]
\expval{[  S_{32} -S_{34} S_{42}  ] S_{13}}
\Biggr\}   .
\end{split}
\end{equation}
By suitably interchanging the integration variables $\xt_3 \leftrightarrow \xt_4$, we can write this in the simpler form:
\begin{equation}
\label{eq:BK_shift}
\begin{split}
&\expval{[\mathcal{H}^\nu, \mathcal{H}^\eta] S_{12}}
=
\qty( \frac{\as \nc}{2\pi^2} )^2
\int \dd[2]{\xt_3} \dd[2]{\xt_4}
\\   
&\times
\Biggl\{
K_{123} 
\Bigl[
K_{124}
\qty( \mathcal{F}_{123} - \mathcal{F}_{124} )
+
 K_{134}
\qty( \mathcal{F}_{134} - \mathcal{F}_{123} )
+
K_{324}
\qty( \mathcal{F}_{324} - \mathcal{F}_{123} )
\Bigr]
\expval{ S_{12} - S_{13} S_{32} }
\\
&
-
\Bigl[
K_{124} 
 K_{143}
\qty( \mathcal{F}_{143} - \mathcal{F}_{124} )
+
K_{123} 
K_{324}
\qty( \mathcal{F}_{324} - \mathcal{F}_{123} )
\Bigr]
\expval{S_{12} - S_{13} S_{34} S_{42}  }
\Biggr\}   .
\end{split}
\end{equation}
Note that, in general, this interchange of variables is not allowed if the individual parts contain divergent integrals. 
Here the resulting integral is finite as can be checked explicitly.

We can make one additional simplification in Eq.~\eqref{eq:BK_shift} to show how this additional piece cancels problematic collinear logarithms in the projectile rapidity BK that have the tendency to drive the dipole amplitude to nonphysical values~\cite{Balitsky:2007feb,Balitsky:2009xg,Lappi:2015fma}. 
This can be seen by using the identity~\cite{Boussarie:2025mzh}:
\begin{equation}
    \int \dd[2]{\xt_4}
    \log(\frac{\abs{\xt_{13}}\abs{\xt_{23}}}{\abs{\xt_{14}}\abs{\xt_{24}}})
    \qty[
    K_{124} 
    -
    K_{134}
    -
    K_{324}
    ]
    =
   - 4\pi
    \log(\frac{\abs{\xt_{12}}}{\abs{\xt_{13}}})
    \log(\frac{\abs{\xt_{12}}}{\abs{\xt_{23}}}),
\end{equation}
which results in
\begin{equation}
\begin{split}
&\expval{[\mathcal{H}^\nu, \mathcal{H}^\eta] S_{12}}
=
-
 \frac{\as^2 \nc^2}{\pi^3} 
\int \dd[2]{\xt_3}
K_{123}
    \log(\frac{\abs{\xt_{12}}}{\abs{\xt_{13}}})
    \log(\frac{\abs{\xt_{12}}}{\abs{\xt_{23}}})
\expval{ S_{12} - S_{13} S_{32} }
\\
&+\qty( \frac{\as \nc}{2\pi^2} )^2
\int \dd[2]{\xt_3} \dd[2]{\xt_4}
\Biggl\{
K_{123} 
\Biggl[
K_{124}
\qty( \mathcal{F}'_{123} - \mathcal{F}'_{124} )
\\
&
+
 K_{134}
\qty(
\log(\frac{\abs{\xt_{34}}}{\abs{\xt_{24}}})
+\mathcal{F}'_{134} - \mathcal{F}'_{123} )
+
K_{324}
\qty(
\log(\frac{\abs{\xt_{34}}}{\abs{\xt_{14}}})
+
\mathcal{F}'_{324} - \mathcal{F}'_{123} )
\Biggr]
\expval{ S_{12} - S_{13} S_{32} }
\\
&
-
\Bigl[
K_{124} 
 K_{143}
\qty( \mathcal{F}_{143} - \mathcal{F}_{124} )
+
K_{123} 
K_{324}
\qty( \mathcal{F}_{324} - \mathcal{F}_{123} )
\Bigr]
\expval{S_{12} - S_{13} S_{34} S_{42}  }
\Biggr\}   ,
\end{split}
\end{equation}
where
\begin{equation}
     \mathcal{F}'_{ABC}
    =
    - \frac{\xt_{AC}^2 - \xt_{BC}^2}{\xt_{AB}^2} \log(
    \frac{\abs{\xt_{AC}}}{\abs{\xt_{BC}}}
    ).
\end{equation}
The first term cancels exactly the double-logarithmic term in the projectile rapidity BK that would lead to a problematic behavior in the collinear region.
The relevant parts for this cancellation were already identified in Refs.~\cite{Boussarie:2025mzh,Boussarie:2025bpq} by considering scheme dependence for a generic target-rapidity regulator, where it was found to stabilize the NLL evolution.
The shift~\eqref{eq:BK_shift} can be recovered from their results by choosing a suitable transverse scale as denoted by $\boldsymbol{r}_{123}^2$ in Ref.~\cite{Boussarie:2025mzh}.

\section{Conclusions}
\label{sec:conclusions}

With the recent progress towards the NLO accuracy in small-$x$ calculations, it has become clear that the proper regularization of rapidity divergences is crucial for accurate numerical predictions and comparisons to the experimental data.
While most of the NLO calculations have been done with a projectile rapidity regulator, it has been indicated that regulators in terms of the target rapidity would provide a clearer physical picture and lead to a better understanding of high-energy factorization.
The main question to be addressed is then how to achieve target-rapidity regularization in a systematic way that can be feasibly calculated.

We have aimed to answer this question in this work by dividing gluon contributions into different modes based on their rapidity structure, in line with the rapidity factorization used in SCET. 
This divides the calculation into two different parts:
\begin{enumerate}
    \item \textit{$n$-collinear modes}: Gluons with a large projectile rapidity. These gluons are regulated using a projectile rapidity regulator.
    \item \textit{Soft modes}: Soft gluons corresponding to the eikonal approximation. These have their own regulator scheme that transforms projectile rapidity divergences into target rapidity.
\end{enumerate}
This regulator scheme agrees with the $\eta$-rapidity regulator often used in SCET calculations~\cite{Chiu:2011qc,Chiu:2012ir}.
In essence, it allows us to naturally include $n$-collinear gluons in the projectile impact factor and $\bar n$-collinear gluons in the target Wilson lines, with the soft gluons providing the connection between different modes.
While this factorization formula~\eqref{eq:factorization_SCET_bare} is still a \textit{conjecture}, we hope that it will clarify the role of rapidity divergences at small $x$.
This regulator scheme has also been used in small-$x$ calculations before~\cite{Kang:2019ysm,Liu:2022ijp}, where it was shown to effectively account for a kinematic constraint of the gluons in terms of the target momentum component.
Additionally, due to its adoption in SCET, we expect this type of a regulator to lead to the correct matching in the collinear or TMD limit without any additional kinematic constraint.

This regulator scheme can also be compared to the existing ones in the small-$x$ literature.
First of all, we expect the final results to agree with the $\eta^-$ scheme from Refs.~\cite{Altinoluk:2025tms,Altinoluk:2026oit}.
However, there are two main advantages in separating the target rapidity regulator into the $n$-collinear and soft modes. 
First, the Fourier transforms in the $\eta^-$ scheme can be particularly complicated due to the addition of transverse momenta with powers of $\eta$.
In the rapidity regulator of this paper, all such Fourier transforms are contained in the soft function where the calculation is especially simple due to the eikonal approximation.
Second, in $\eta^-$ it is not completely clear how the powers of $(k^-)^\eta$ should be handled when the corresponding gluon crosses the shockwave, due to the difference in the gluon's minus momenta before and after the shockwave.
In our regularization scheme, the corresponding $(k^-)^\eta$ factors are included in the soft function, with the powers appearing at the level of the vertex instead of the propagator.
This naturally leads to the symmetric factor $(k_\text{before}^- k_\text{after}^-)^{\eta/2}$ without any ambiguity.

Our regulator scheme is also compelling due to the ability to use the existing NLO results with the projectile regulator, as only the soft function needs to be calculated.
The soft function only depends on the structure of the Wilson-line correlator and is completely agnostic about the rest of the hard process.
Serendipitously, it turns out that the soft function can be calculated in a very compact way for an arbitrary Wilson-line correlator, in an analogous manner to the JIMWLK evolution dictating the high-energy evolution of the Wilson-line correlator.
This means that, in practice, one can calculate target-rapidity results from the existing projectile ones by simply identifying the Wilson-line correlator appearing in the calculation and applying the shift operator~\eqref{eq:shift_operator}.
As demonstrated in Sec.~\ref{sec:Wilson-line-shift}, the application of this shift is straightforward due to its structure as a derivative operator, and the obtained shifts can be directly applied to any process requiring 2- and 4-point Wilson-line correlators.

As a direct consequence of the generic shift operator, we have also been able to derive the NLO JIMWLK equation using a target rapidity regulator.
In contrast to previous works resumming collinear logarithms or applying the kinematic constraint~\cite{Beuf:2014uia,Iancu:2015joa,Iancu:2015vea,Ducloue:2019ezk,Armesto:2025dwd,Kovner:2023vsy,Kovner:2026nzm}, our result is completely local in rapidity, does not require additional momentum scales, and does not involve additional resummations of $\alpha_s$.
As we have demonstrated for the NLO BK, this structure is enough to cancel the problematic double logarithms that have been demonstrated to destabilize the projectile-rapidity NLO BK~\cite{Lappi:2015fma,Lappi:2016fmu}.
A similar version of the NLO BK, with the cancellation of the double logarithms, has been shown to lead to numerically stable evolution~\cite{Boussarie:2025mzh}.
We expect this to extend to the NLO target-rapidity JIMWLK presented here.

In conclusion, we propose a systematic method for regulating rapidity divergences at small $x$ in terms of the target rapidity.
While the regulator scheme rests upon a conjectured form of the high-energy factorization, we plan to study the proposed factorization more rigorously in the future.
Connections to other works in target rapidity~\cite{Altinoluk:2025tms,Boussarie:2025bpq,Altinoluk:2026oit} support our results.
We hope that this work further clarifies the structure of rapidity divergences at small $x$ and leads to improved phenomenological applications at NLO.

\section{Acknowledgments}
The authors would like to thank Yacine Mehtar-Tani and Michael Saavedra for discussions.
Z.K. is supported by the National Science Foundation under grant No.~PHY-2515057. This work is also supported by the U.S. Department of Energy, Office of Science, Office of Nuclear Physics, within the framework of the Saturated Glue (SURGE) Topical Theory Collaboration. 
J.P. is supported by the UPSaclay STAR $\varphi$ programme that has received funding from the European Union’s COFUND action, a part of the Marie Skłodowska-Curie Actions Program within the European Commission MSCA framework, UPSaclay STAR $\varphi$ Grant Agreement ID: 101216532, co-funded by the European Union. Views and opinions expressed are however those of the author(s) only and do not necessarily reflect those of the European Union or European Research Executive Agency. Neither the European Union nor the REA can be held responsible for them.

\bibliographystyle{JHEP-2modlong.bst}
\bibliography{references.bib}

\end{document}